\documentclass[conference]{IEEEtran}
\IEEEoverridecommandlockouts

\usepackage{amsmath,amssymb,amsfonts}
\usepackage{graphicx}
\usepackage{booktabs}
\usepackage{mathtools}
\usepackage{algorithm}
\usepackage{algpseudocode}

\usepackage[style=ieee]{biblatex}
\begin{document}

\title{Uncertain-Input Wiener--Laguerre Models}

\author{
\IEEEauthorblockN{Rahul Manavalan}
\IEEEauthorblockA{
Department of Mathematical Statistics\\
Center for Mathematical Sciences, Lund University\\
rahul.manavalan@matstat.lu.se
}
\and
\IEEEauthorblockN{Filip Tronarp}
\IEEEauthorblockA{
Department of Mathematical Statistics\\
Center for Mathematical Sciences \\  
Lund University
}
}

\maketitle

\begin{abstract}
We study predictive uncertainty quantification for nonlinear system identification with noisy inputs. A Gaussian-process posterior for the latent input is propagated through a Wiener--Laguerre model with a random-feature nonlinearity and Bayesian linear readout. The resulting feature moments provide closed-form predictive moments and a decomposition of uncertainty into coefficient, input, interaction, and residual terms. Numerical experiments on Wiener, Hammerstein, and parallel Wiener--Hammerstein systems show accurate estimation of both predictive mean and variance, including under structural model mismatch.
\end{abstract}


\section{Introduction}
Nonlinear system identification can be viewed as an operator-learning problem \cite{kovachki2024operator}, in which a causal operator mapping an input function space $\mathcal{U}$ to an output function space $\mathcal{Y}$ is inferred from noisy observations of input--output pairs. More specifically, we consider the setting in which this operator is learned from a single input--output trajectory $(u,y)$ observed at discrete time points on $[0,T]$, and the objective is to predict the output $y$ on a future interval $[T,T_e]$ conditioned on the corresponding input $u$.

In many controlled system-identification settings, the input $u$ is prescribed by the experimenter and can therefore be treated as effectively noise-free. Typical examples include prescribed voltages, reference trajectories, and designed excitation signals. In other applications, however, the input itself is measured and may be significantly corrupted by noise. Examples include powertrain-control systems \cite{grasev2026nonlinear} and sensory measurements in neuroscience \cite{Wu2006-ew}. In such settings, we model the observed input and output as
\begin{equation}
\widetilde u_k=u_k+\eta_k^u,\qquad
\widetilde y_k=y_k+\eta_k^y,
\label{eq:measurements}
\end{equation}
where $\eta_k^u, \eta_k^y$ denote the measurement errors in the inputs and outputs, respectively. 

A classical approach to nonlinear system identification is provided by Wiener models. Named after Norbert Wiener, these models trace their origins to his foundational work on nonlinear systems and cybernetics \cite{wiener1958nonlinear}. The associated identification framework was subsequently developed through the Wiener-kernel methods of Lee and Schetzen \cite{LeeSchetzen1965}, while later work introduced structured combinations of linear dynamics and static nonlinearities \cite{BillingsFakhouri1982}. 
Laguerre basis models then provided a parsimonious representation of the linear dynamical component \cite{wahlberg1991laguerre}.

A substantial literature addresses estimation of Wiener and related block-oriented models. Maximum-likelihood methods were developed in~\cite{HagenbladLjung2000,HagenbladLjungWills2008}; Hammerstein--Wiener structures and broader block-oriented identification are treated in~\cite{WillsSchonLjungNinness2013,SchoukensTiels2017}. Probabilistic formulations include Bayesian semi parametric, kernel-based, and Bayesian nonparametric Wiener identification~\cite{LindstenSchonJordan2013,risuleo2018semiparametric,risuleo2019bayesianwiener}, as well as recursive and variational Bayesian methods for process disturbances, parameter uncertainty, and outliers~\cite{jing2017wiener,guo2017eivvb,liu2021wienervb}. These approaches provide probabilistic descriptions of unknown system quantities, but typically regard the externally supplied input sequence as e exactly observed.

Noisy inputs have traditionally been treated through errors-in-variables methods. The linear case is classical~\cite{Soderstrom2007}; for Wiener systems, recursive errors-in-variables identification was considered in~\cite{MuChen2013}. Wahlberg, Welsh, and Ljung showed that process noise in a Wiener system gives rise to a nonlinear errors-in-variables problem~\cite{WahlbergWelshLjung2014}, with subsequent indirect-inference and performance-analysis developments in~\cite{WahlbergWelshLjung2015,WahlbergLjung2018}. These works are primarily concerned with consistent or efficient estimation in the presence of disturbances. 

A related but distinct problem is to quantify how uncertainty in a noisy external input propagates to uncertainty in the predicted output. 
The closest formulation from this perspective is the uncertain-input framework of Risuleo, Bottegal, and Hjalmarsson~\cite{risuleo2019uncertaininput}, where a latent input to a linear dynamical system is modeled probabilistically. Related ideas appear in Gaussian-process regression with uncertain regressors~\cite{girard2003uncertaininputs} and in online Gaussian-process system identification with noisy inputs~\cite{bijl2017sonig}. For a Wiener system, however, the nonlinear map changes the problem fundamentally. Even if
\[
u\mid\widetilde u\sim\mathcal N(m_u,C_u),
\]
the pushforward through the non-linearity, say $u\mapsto h(Gu)$ is generally non-Gaussian and state-dependent. Replacing the latent input by a single smoothed trajectory therefore discards the uncertainty that should be propagated through the nonlinear model. In this work, we address this very problem. 

We model the latent input using a Gaussian process and propagate posterior samples through a Wiener--Laguerre model. The linear dynamical component is represented in a Laguerre basis, while the static nonlinearity is modeled using a random-feature neural network. A Bayesian linear readout is then fitted in the resulting nonlinear feature space. The first two moments of the propagated features yield closed-form predictive moments and a decomposition of the predictive variance into coefficient, propagated-input, interaction, and residual uncertainty. Split-conformal calibration is used optionally to correct the overall scale of the predictive intervals.

The main contributions are an uncertain-input Wiener--Laguerre formulation, a moment-based decomposition of predictive uncertainty after nonlinear propagation, and numerical validation on Wiener, Hammerstein, and parallel Wiener--Hammerstein systems, including structurally misspecified cases. Because the experiments are synthetic, oracle predictive moments are available for direct evaluation of both the predictive mean and variance. Comparisons with these oracle quantities demonstrate the accuracy of the proposed predictive model and its uncertainty estimates.

\section{Methodology}

We consider the uncertain-input Wiener model
\begin{align}
\widetilde u_k &= u_k+\eta_k^u, &
z_{k+1} &= A_\lambda z_k+B_\lambda u_k, &
y_k &= h(z_k)+\eta_k^y ,
\end{align}
with chronological training, calibration, and test intervals
$\mathcal I_{\rm tr}<\mathcal I_{\rm cal}<\mathcal I_{\rm te}$.
A Gaussian process is fitted to the noisy input measurements, giving
\begin{equation}
u\mid\widetilde u\sim\mathcal N(m_u,C_u).
\label{eq:inputposterior}
\end{equation}
Rather than replacing the latent input by the posterior mean $m_u$, we retain the full posterior and propagate its uncertainty through the nonlinear model. To do so, we draw complete trajectories $u^{(j)}$, evolve them through the Laguerre state recursion, and construct nonlinear features
\begin{equation}
\psi_k^{(j)}
=
\begin{bmatrix}
1 & z_k^{(j)\top} &
K^{-1/2}\tanh(\Omega z_k^{(j)}+b)^\top
\end{bmatrix}^{\top}.
\end{equation}
The resulting feature distribution is summarized by its first two empirical moments,
\begin{align}
\bar\psi_k &= \frac1M\sum_{j=1}^M\psi_k^{(j)},\\
\Gamma_k &=
\frac1{M-1}\sum_{j=1}^M
(\psi_k^{(j)}-\bar\psi_k)(\psi_k^{(j)}-\bar\psi_k)^\top ,
\label{eq:moments}
\end{align}
which capture the effect of the uncertain input after propagation through the dynamics and the nonlinearity.

We then use a Bayesian linear readout,
\[
y_k=\psi_k^\top w+\varepsilon_k,\qquad
p(w)=\mathcal N(0,\tau^2I),\qquad
q(w)=\mathcal N(\mu,S),
\]
with $S \succ 0$ and
$\varepsilon_k\sim\mathcal N(0,\sigma_{\rm model}^2)$.
Assuming independence between $w$ and the propagated feature uncertainty, the predictive mean is
\begin{equation}
m_k=\bar\psi_k^\top\mu,
\label{eq:mean}
\end{equation}
while the predictive variance follows from the law of total variance,
\begin{equation}
\begin{aligned}
v_k={}&
\underbrace{\bar\psi_k^\top S\bar\psi_k}_{v_k^{\rm coeff}}
+\underbrace{\mu^\top\Gamma_k\mu}_{v_k^{\rm input}}
+\underbrace{\operatorname{tr}(S\Gamma_k)}_{v_k^{\rm int}}
+\underbrace{\sigma_{\rm model}^2}_{v_k^{\rm res}} .
\end{aligned}
\label{eq:variance}
\end{equation}
The four terms represent uncertainty in the readout coefficients, propagated input uncertainty, their interaction, and residual model uncertainty.
For training, we reconstruct the output as
\[
y\mid\widetilde y_{\rm tr}\sim\mathcal N(m_y,C_y).
\]
Combining this uncertainty with the model predictive variance gives the effective covariance
\[
\Sigma_{\rm eff}
=
C_y+\operatorname{diag}(v).
\]
With
\[
r=m_y-m,
\]
the Gaussian negative log-likelihood of the discrepancy is
\[
\frac12r^\top\Sigma_{\rm eff}^{-1}r
+
\frac12\log\det\Sigma_{\rm eff},
\]
up to an additive constant. We therefore minimize
\begin{equation}
\mathcal J(\mu, S, \sigma_{\textrm{model}})=
\frac12r^\top\Sigma_{\rm eff}^{-1}r
+\frac12\log\det\Sigma_{\rm eff}
+\beta\,\mathrm{KL}(q\|p),
\label{eq:objective}
\end{equation}
where the final term regularizes the Bayesian readout toward its prior. Since both the prior and variational posterior are Gaussian, the regularization term is available in closed form. 
\begin{equation}
\mathrm{KL}(q\|p)
=
\frac12
\left[
\frac{\operatorname{tr}(S)+\mu^\top\mu}{\tau^2}
-d
+d\log\tau^2
-\log\det S
\right],
\end{equation}
where $d$ denotes the dimension of $w$.

Algorithm~\ref{alg:pwl-uq} summarizes the complete inference-and-prediction pipeline. The essential distinction from a plug-in treatment is that the posterior covariance $C_u$ is retained through the nonlinear transformation. As a result, the terms involving $\Gamma_k$ inherit the state dependence generated by nonlinear uncertainty propagation.

Conformal calibration, when used, is applied only after the probabilistic model has been constructed. It leaves the predictive mean and the temporal structure of $v_k$ unchanged, and only rescales the final predictive intervals using held-out calibration residuals.

\begin{algorithm}[t]
\caption{Uncertain-Input Wiener--Laguerre Prediction}
\label{alg:pwl-uq}
\begin{algorithmic}[1]
\Require Measurements $(\widetilde u,\widetilde y)$; sets
$\mathcal I_{\rm tr},\mathcal I_{\rm cal},\mathcal I_{\rm te}$;
Laguerre parameters; number of samples $M$.
\State Infer
$u\mid\widetilde u\sim\mathcal N(m_u,C_u)$ and
$y\mid\widetilde y_{\rm tr}\sim\mathcal N(m_y,C_y)$.
\For{$j=1,\ldots,M$}
    \State Draw $u^{(j)}\sim\mathcal N(m_u,C_u)$.
    \State Propagate $u^{(j)}$ through the Laguerre dynamics and compute $\psi_k^{(j)}$.
\EndFor
\State Compute $(\bar\psi_k,\Gamma_k)$ from \eqref{eq:moments}.
\State Estimate $(\mu,S,\sigma_{\rm model}^2)$ by minimizing \eqref{eq:objective}.
\State Compute $(m_k,v_k)$ from \eqref{eq:mean}--\eqref{eq:variance}.
\If{split-conformal calibration is used}
    \State Compute
    $R_k=|\widetilde y_k-m_k|/\sqrt{v_k}$ on $\mathcal I_{\rm cal}$
    and its empirical quantile $c_\alpha$.
    \State Return
    $[m_k-c_\alpha\sqrt{v_k},\,m_k+c_\alpha\sqrt{v_k}]$
    on $\mathcal I_{\rm te}$.
\Else
    \State Return
    $m_k\pm z_{1-\alpha/2}\sqrt{v_k}$
    on $\mathcal I_{\rm te}$.
\EndIf
\end{algorithmic}
\end{algorithm}
\section{Numerical Experiments}

We consider three synthetic benchmarks with increasing departure from the assumed Wiener structure. The first is a Wiener system, for which the model is correctly specified. We then consider Hammerstein and parallel Wiener--Hammerstein systems to assess robustness under structural mismatch. As a baseline, we use the uncertain-input linear model of Risuleo, Bottegal, and Hjalmarsson \cite{risuleo2019uncertaininput}. Since the data-generating mechanisms are known, oracle predictive moments can be computed and used to evaluate both mean and variance estimation.

\subsection{Wiener system}

\begin{figure}[t]
    \centering
    \includegraphics[width=\linewidth]{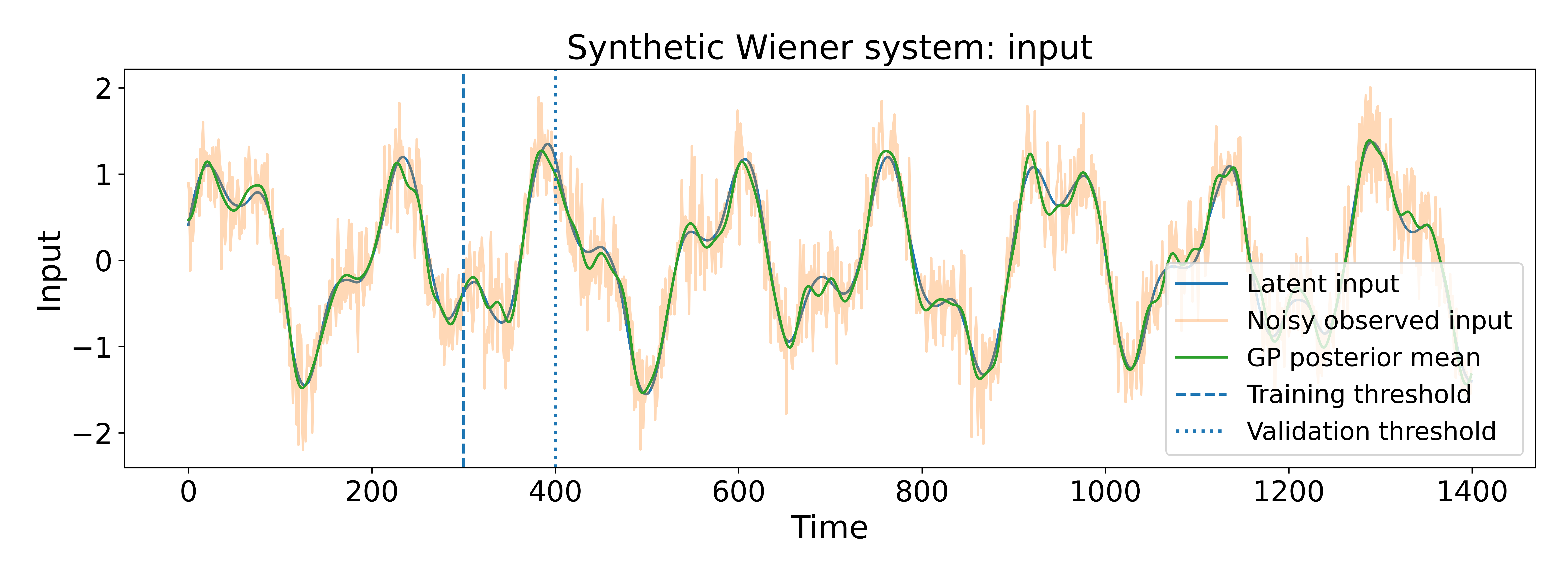}
    \includegraphics[width=\linewidth]{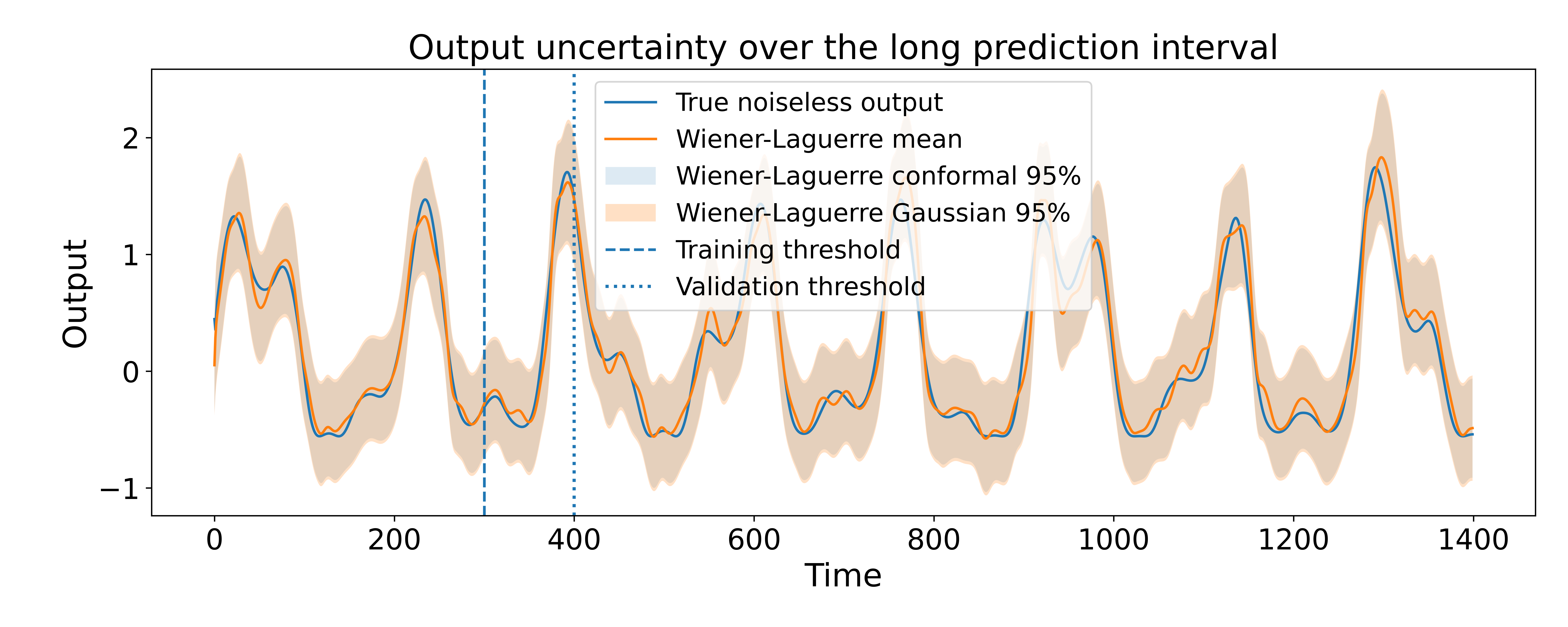}
    \includegraphics[width=\linewidth]{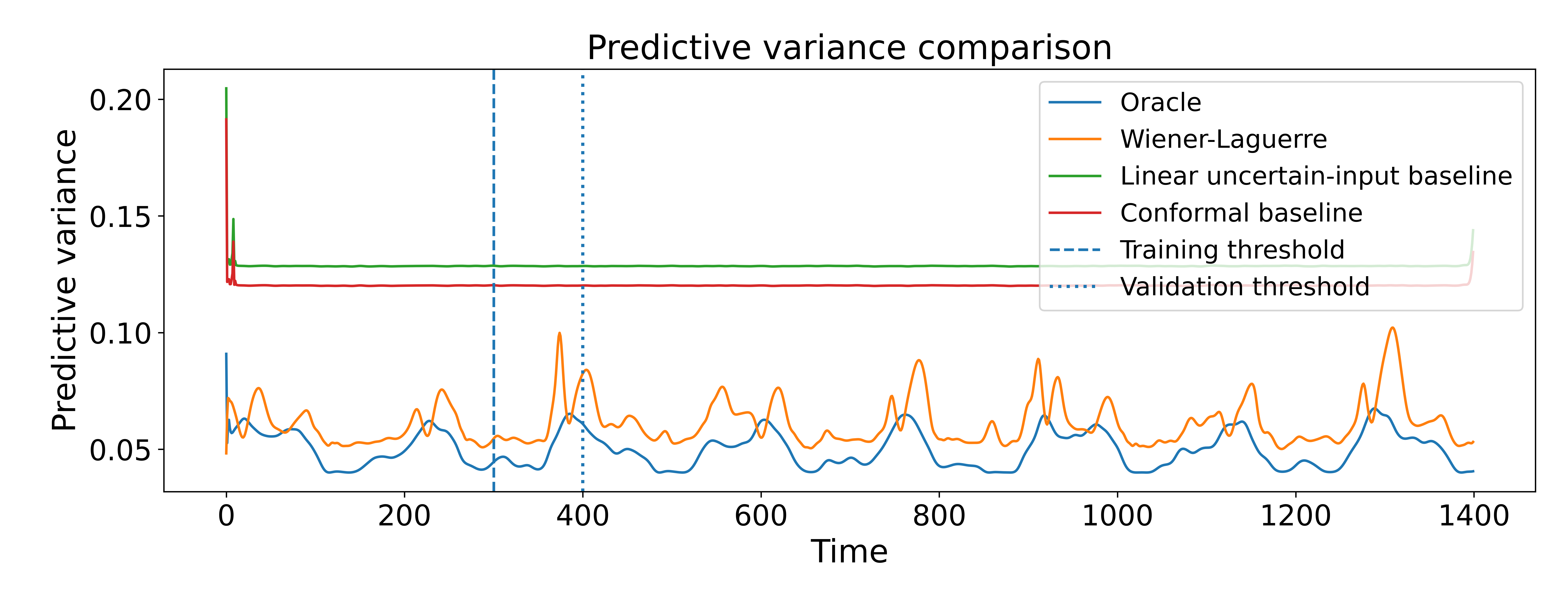}
    \caption{Synthetic Wiener system. Top: latent input, noisy measurements, and GP reconstruction. Middle: noiseless output, predictive mean, and uncertainty intervals. Bottom: oracle, proposed, and uncertain-input linear predictive variances. Dashed vertical lines indicate the training and calibration boundaries.}
    \label{fig:wiener}
\end{figure}

The correctly specified Wiener example provides the clearest test of whether uncertainty in the input is propagated meaningfully through the nonlinear model. Figure~\ref{fig:wiener} shows that the proposed predictor tracks both the output trajectory and the temporal modulation of the oracle variance, whereas the uncertain-input linear model substantially overestimates the uncertainty.

\begin{table}[t]
\caption{Predictive performance: Wiener system.}
\label{tab:synthetic_wiener}
\centering
\small
\begin{tabular}{lrrr}
\toprule
Method & Mean RMSE & Var. RMSE & Mean var. \\
\midrule
Oracle & 0.0000 & 0.0000 & 0.0495 \\
UI linear & 0.2593 & 0.0794 & 0.1286 \\
UI linear + conf. & 0.2593 & 0.0711 & 0.1202 \\
\textbf{Ours} & \textbf{0.1173} & \textbf{0.0138} & \textbf{0.0615} \\
\bottomrule
\end{tabular}
\end{table}

The same behavior is reflected in Table~\ref{tab:synthetic_wiener}. Both the predictive mean and variance are substantially closer to the oracle than those of the uncertain-input linear model. In particular, the reduction in variance error is not merely a consequence of rescaling, since the proposed model also captures its temporal variation.

\subsection{Hammerstein system}

\begin{figure}[t]
    \centering
    \includegraphics[width=\linewidth]{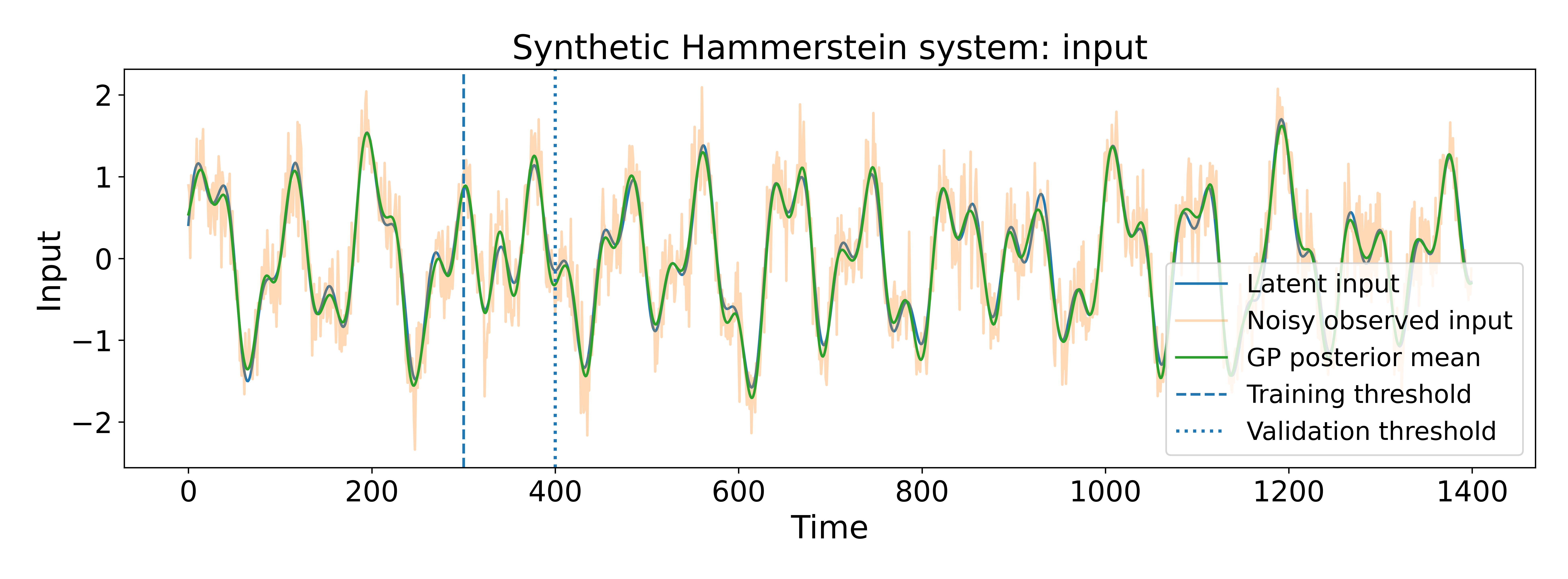}
    \includegraphics[width=\linewidth]{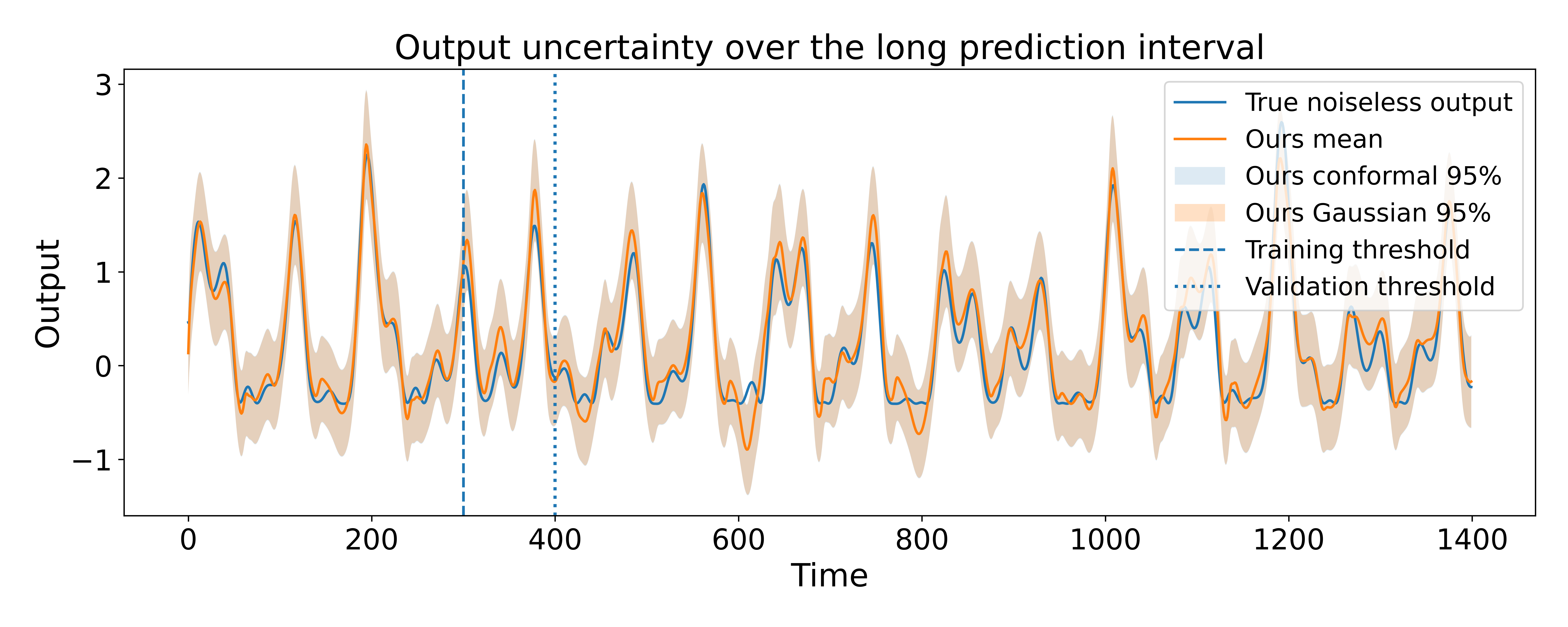}
    \includegraphics[width=\linewidth]{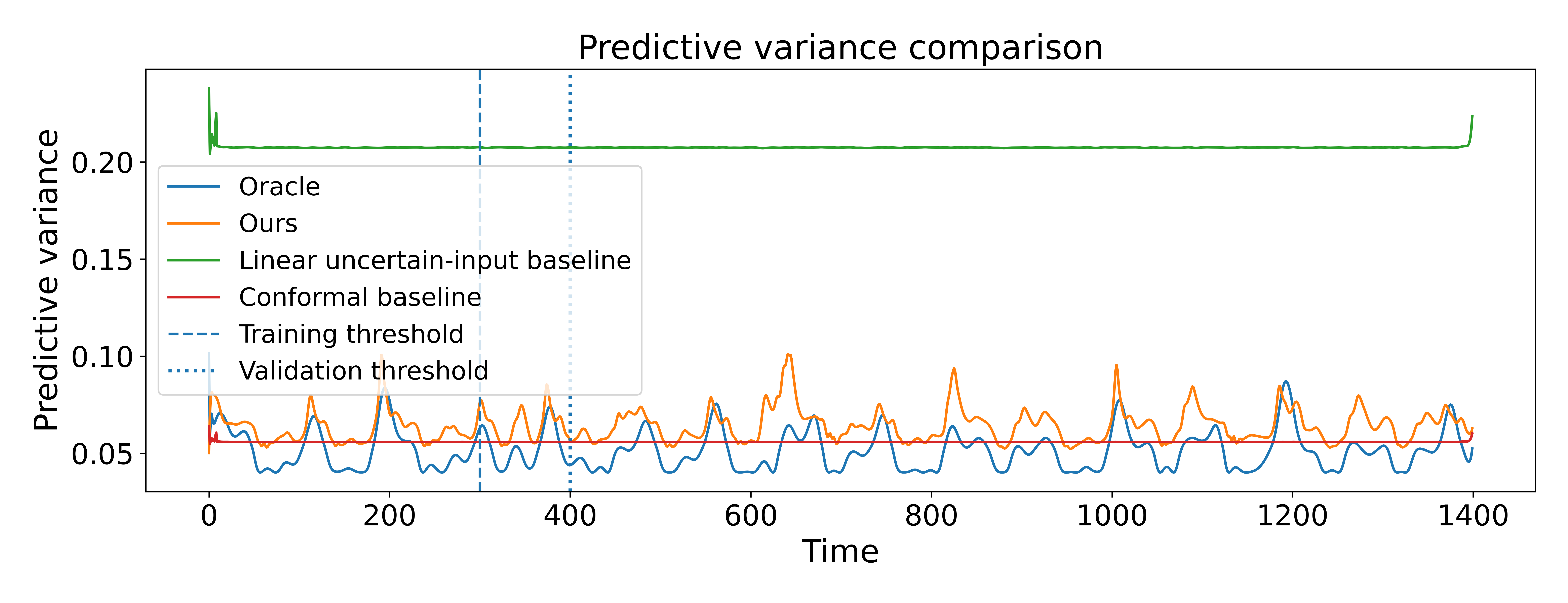}
    \caption{Synthetic Hammerstein system. Top: latent input, noisy measurements, and GP reconstruction. Middle: noiseless output, predictive mean, and uncertainty intervals. Bottom: oracle, proposed, and uncertain-input linear predictive variances.}
    \label{fig:hammerstein}
\end{figure}

We next reverse the order of the linear and nonlinear blocks. This deliberately violates the assumed Wiener architecture and therefore tests whether the representation remains useful under model mismatch. Despite this change, the proposed method continues to improve the predictive mean substantially while retaining a variance estimate close to the oracle.

\begin{table}[t]
\caption{Predictive performance: Hammerstein system.}
\label{tab:synthetic_hammerstein}
\centering
\small
\begin{tabular}{lrrr}
\toprule
Method & Mean RMSE & Var. RMSE & Mean var. \\
\midrule
Oracle & 0.0000 & 0.0000 & 0.0509 \\
UI linear & 0.3450 & 0.1569 & 0.2075 \\
UI linear + conf. & 0.3450 & \textbf{0.0109} & 0.0558 \\
\textbf{Ours} & \textbf{0.1586} & 0.0153 & 0.0646 \\
\bottomrule
\end{tabular}
\end{table}

This example also illustrates the role of conformal calibration. The calibrated uncertain-input linear model attains the smallest variance RMSE, but its mean prediction is unchanged. Thus conformal rescaling can correct the overall uncertainty scale, whereas nonlinear uncertainty propagation improves the predictive model itself.

\subsection{Parallel Wiener--Hammerstein system}

\begin{figure}[t]
    \centering
    \includegraphics[width=\linewidth]{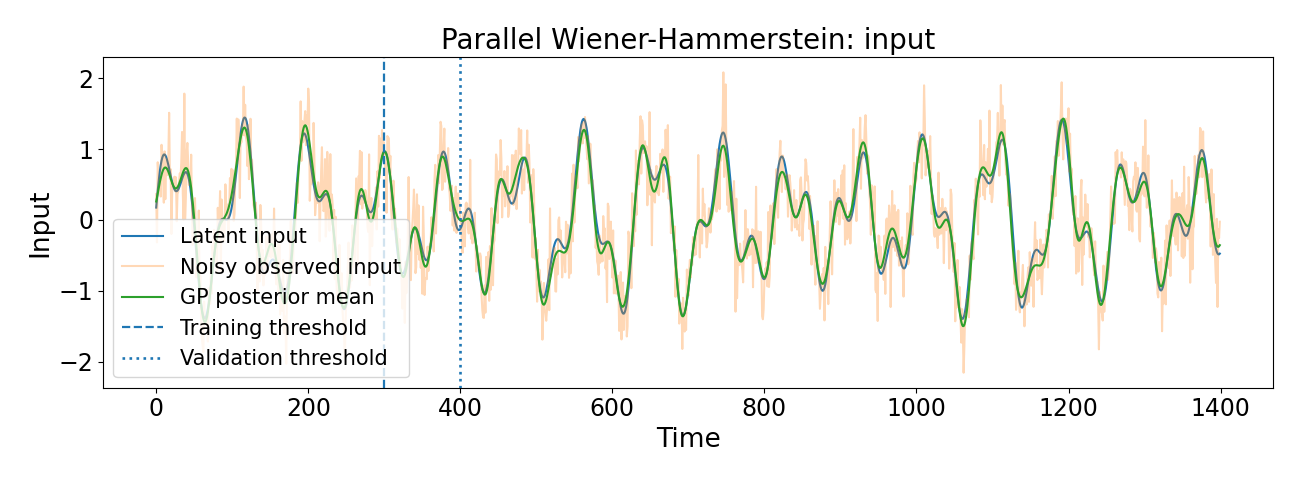}
    \includegraphics[width=\linewidth]{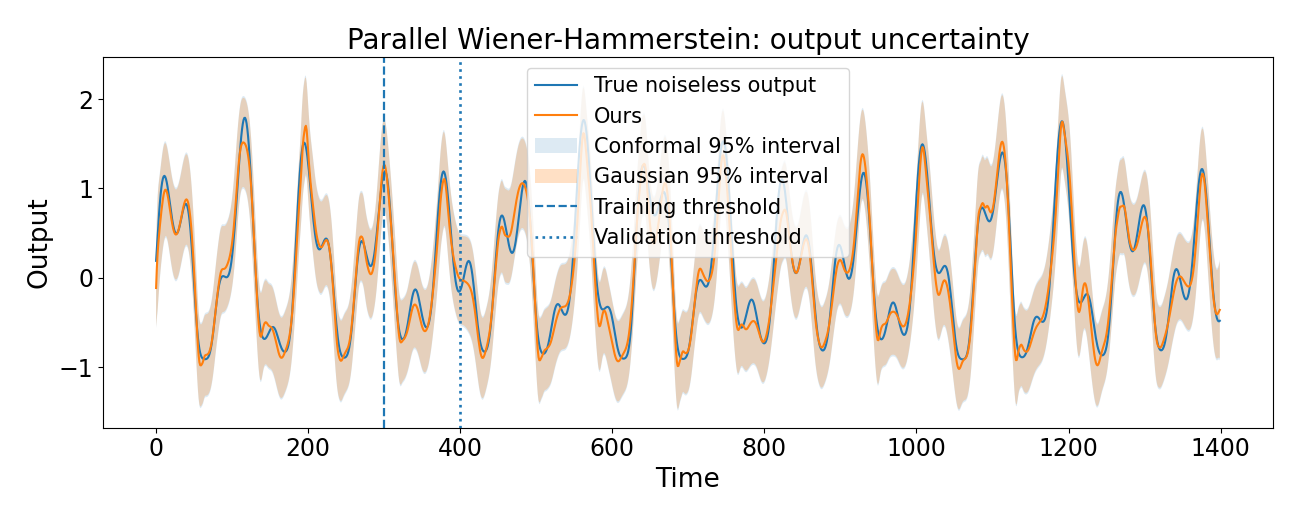}
    \includegraphics[width=\linewidth]{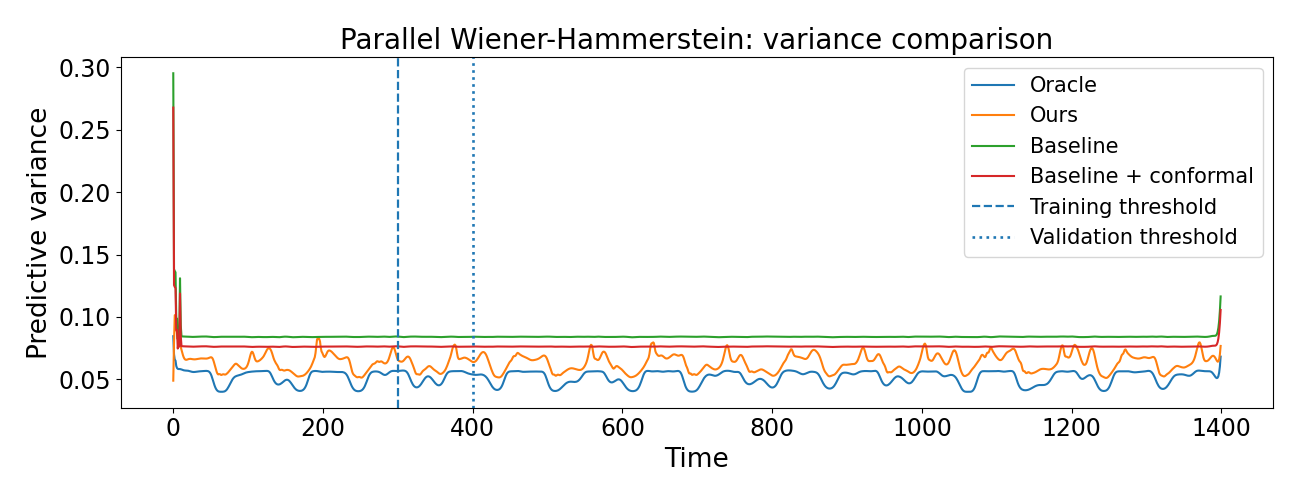}
    \caption{Synthetic parallel Wiener--Hammerstein system. Top: latent input, noisy measurements, and GP reconstruction. Middle: noiseless output, predictive mean, and uncertainty intervals. Bottom: oracle, proposed, and uncertain-input linear predictive variances.}
    \label{fig:pwh}
\end{figure}

Finally, we consider a parallel Wiener--Hammerstein system, which introduces a more substantial structural mismatch through multiple dynamical branches. The proposed model nevertheless retains good predictive accuracy and follows the state-dependent oracle variance more closely than the uncertain-input linear alternatives.

\begin{table}[t]
\caption{Predictive performance: parallel Wiener--Hammerstein system.}
\label{tab:synthetic_pwh}
\centering
\small
\begin{tabular}{lrrr}
\toprule
Method & Mean RMSE & Var. RMSE & Mean var. \\
\midrule
Oracle & 0.0000 & 0.0000 & 0.0515 \\
UI linear & 0.1470 & 0.0331 & 0.0842 \\
UI linear + conf. & 0.1470 & 0.0254 & 0.0764 \\
\textbf{Ours} & \textbf{0.0962} & \textbf{0.0125} & \textbf{0.0634} \\
\bottomrule
\end{tabular}
\end{table}

Taken together, the three examples suggest that the benefit of nonlinear uncertainty propagation does not disappear as soon as the Wiener assumption is violated. The proposed model performs best in the correctly specified setting, but continues to provide accurate predictive means and useful state-dependent variance estimates under moderate structural mismatch.

\section{Discussion and Future Work}

The numerical experiments support the central premise of the proposed approach: uncertainty in a noisy input should be propagated through the nonlinear system rather than collapsed to a single reconstructed trajectory. Across the considered benchmarks, the proposed Wiener--Laguerre model provides substantially more accurate estimates of both the predictive mean and variance than the uncertain-input linear baseline. Notably, these results are obtained without conformal calibration, so the reported variance accuracy reflects the probabilistic model itself rather than a post-hoc rescaling of the predictive intervals.
The Bayesian regularization of the readout is also important in practice. In particular, removing the KL term leads to systematically deflated predictive variances, indicating that regularization is not merely numerical but plays a direct role in maintaining meaningful coefficient uncertainty. The current experiments additionally require choices of the number of random features, the Laguerre order, and the Laguerre parameter $\lambda$. These quantities were selected to provide an adequate representation for each problem, and the resulting performance suggests that the proposed construction offers a competitive nonlinear alternative to existing uncertain-input models.

Several questions remain open. First, the method should be evaluated on a broader range of nonlinear dynamical systems and, ultimately, on measured data. Second, the optimization problem underlying the Bayesian readout deserves further analysis, including conditions for convergence and the dependence of the obtained solution on initialization and regularization. A systematic sensitivity study with respect to the number of random features, Laguerre order, $\lambda$, the KL weight, and the number of posterior trajectories would also clarify the robustness of the method and provide practical guidance for parameter selection.

The present uncertainty representation is based only on the first two moments of the propagated feature distribution. While this is sufficient for the predictive mean and variance considered here, stronger nonlinearities or non-Gaussian input posteriors may require higher-order information or a more expressive approximation of the propagated distribution. Finally, the sequential structure of the problem suggests a natural connection with nonlinear filtering. Reformulating the complete uncertain-input identification and prediction pipeline within an extended Kalman filtering, or more generally Bayesian filtering, framework is an interesting direction for future work.

\newpage 

\section*{Acknowledgements}

This work was partially supported by the Wallenberg AI, Autonomous Systems and Software Program (WASP), funded by the Knut and Alice Wallenberg Foundation.

\printbibliography

\end{document}